\documentclass[11pt,a4paper]{article}
\usepackage[utf8]{inputenc}\usepackage[T1]{fontenc}\usepackage{lmodern}
\usepackage[margin=2.5cm]{geometry}
\usepackage{amsmath,amssymb,graphicx}
\usepackage[authoryear,round]{natbib}
\usepackage{authblk}
\usepackage{doi}
\hypersetup{colorlinks=true, linkcolor=blue, citecolor=blue, urlcolor=blue}

\title{The Origin of High-Energy Neutrinos in Starburst Galaxies and non-jetted Active Galactic Nuclei}
\author[1,2]{Enrico Peretti\thanks{enrico.peretti.science@gmail.com}}
\affil[1]{INAF, Istituto Nazionale di Astrofisica, Osservatorio Astronomico di Arcetri, Largo E. Fermi 5, 50125, Florence, Italy}
\affil[2]{Astroparticule et Cosmologie, Universite Paris Cité, 10 Rue Alice Domon et Léonie Duquet, F-75013, Paris, France}
\date{}

\begin{document}
%TC:ignore
%\onecolumn
%\firstpage{1}

\title%[High-Energy Neutrinos from Starbursts and Active Galactic Nuclei]
{The Origin of High-Energy Neutrinos in Starburst Galaxies and non-jetted Active Galactic Nuclei} 

%\author[\firstAuthorLast ]{\Authors} %This field will be automatically populated
%\address{} %This field will be automatically populated
%\correspondance{} %This field will be automatically populated

%\extraAuth{}

\maketitle

\begin{abstract}

%\section{}
The origin of high-energy neutrinos is an unsolved puzzle.
The lack of firm detections of individual sources suggests that they may be produced by a large population of relatively faint extragalactic emitters. 
Starburst galaxies and non-jetted active galactic nuclei are particularly promising candidates, combining substantial non-thermal particle energy budgets with relatively low individual source luminosities. 
Consistent with this picture, recent observations provide intriguing evidence for neutrino emission from nearby Seyfert galaxies, which host non-jetted nuclear activity and may also harbor starburst regions. 
Both starburst galaxies and non-jetted active galactic nuclei host several potential particle acceleration sites, as well as interaction regions that can be partially or highly opaque to gamma rays. 
This review provides an overview of the physical processes shaping the non-thermal particle populations and their multimessenger signatures in these environments.

%\tiny
% \keyFont{ \section{Keywords:} 
\end{abstract}
%TC:endignore

\section{Introduction}

The discovery of the isotropic diffuse neutrino flux by IceCube in the TeV-PeV domain opened a new window on the Cosmos \citep{IceCube2013_Discovery,Ahlers2018_Window}. 
A decade of observations has revealed that this spectrum extends from a few TeV up to tens of PeV, featuring strong indications for a spectral break around 30 TeV, separating two power-law regimes ($N(E)\propto E^{-\alpha}$) with a low-energy index $\alpha_1<2$, and a high-energy index $\alpha_2>2.5$ \citep{IceCube2026_break}.
In addition, KM3NeT recently proved that we can expect neutrinos with energy $\gtrsim 10^2 \, \rm PeV$ \citep{KM3NeT2025} motivating upcoming generations of observatories \citep[such as GRAND, HERON, P-ONE, TRIDENT and HUNT;][]{GRAND2020,Kotera2025,P-ONE2020,TRIDENT2023,Chen2026HUNT}.

High-energy neutrino astronomy has thus become a key complement to cosmic-ray and multiwavelength studies, allowing a firm identification of emission powered by hadronic (e.g. proton-proton; hereafter $pp$) and photohadronic (e.g. proton-photon; hereafter $p \gamma$) interactions. 
Despite their potential as cosmic messengers, neutrinos' weak interaction cross section makes their sources difficult to study.
In fact, the observation of astrophysical neutrinos in the TeV-PeV domain has become possible only through large-volume neutrino telescopes~\citep{IceCube_paper2017,KM3NeT_paper2016,BAIKAL_paper1997,ANTARES_paper2011}.
Limited by statistics, only the isotropic diffuse flux and Galactic plane emission have been firmly detected \citep{IceCube_Galactic2023,IceCube_Gal_plane_2026}, with the latter signal potentially arising from a combination of diffuse emission and a population of sources \citep{Vecchiotti2023,Ambrosone2024b}.

Interestingly, the newly established Galactic component is substantial in the inner Galactic plane, but it accounts only $\sim10\%$ of the all-sky astrophysical neutrino flux at $E_\nu\sim20$ TeV \citep{IceCube_Galactic2026}. 
Therefore, it does not saturate the low-energy diffuse flux measured by IceCube, meaning that the dominant sources of high-energy neutrinos are expected to be extragalactic.

The lack of firm ($>\mathbf{5 \sigma}$) detections of individual powerful sources, as well as the absence of a dominant population-level signal from blazars~\citep{IceCube_Blazar1_2017,IceCube_blazar2_2022,Bellenghi2023}, galaxy clusters \citep{IceCube2022_GC}, gamma-ray bursts~\citep{IceCube_GRB2022} and tidal disruption events~\citep{IceCube2026_TDE} suggests that the sources dominating the isotropic diffuse flux are intrinsically dim compared to the brightest extragalactic sources \citep{Kathrine2025}.  
Recently, some Seyfert galaxies---a class of non-jetted Active Galactic Nuclei (AGN)---have shown compelling evidence of neutrino emission at energies $\lesssim 10^2 \, \rm TeV$ \citep{Neronov2024,IceCube2025b}. 
They have also been proposed as potential neutrino sources below $10^2$ TeV \citep{Padovani2024,Ambrosone2024,Fiorillo2025_Diffuse-turb,Testagrossa2026}, owing to the high gamma-ray opacity of their environments, consistent with the constraints from Fermi-LAT observations \citep{Murase2016,Bechtol2017}. However, the origin of the diffuse isotropic neutrino flux at higher energies remains an open question. Among the physically-motivated contributors to this high-energy neutrino background are jetted and non-jetted AGN \citep{Dammando2026}, galaxy clusters \citep[][]{Murase2013,Hussain2021}, tidal disruption events \citep[][]{Winter2023}, gamma-ray bursts \citep{Kimura2023} and starburst galaxies \citep{Peretti2020,Peretti2022}. Together with non-jetted AGN, starburst galaxies offer an interesting dichotomy for understanding the astrophysical neutrino sky.

This review focuses on the parent cosmic-ray proton populations powering neutrino emission in starburst galaxies and non-jetted AGN, discussing their acceleration mechanisms, transport, and interactions in the different environments characterizing such sources.

\section{Starburst Galaxies}
\label{Sec: SBG}

Starburst galaxies (SBGs) are characterized by extreme rates of star formation that can be hundreds of times greater than the one in our Galaxy. 
The star-forming activity of SBGs is often localized in compact sub-kpc scale regions, the starburst nuclei (SBNi). 
The pressure and power released by young stars and supernovae in such regions can result in powerful outflows extending for several kpc in the host galactic halo \citep{Veilleux2005}. 
As discussed below, both SBNi and their winds can host particle acceleration sites and promising environmental properties for the production of neutrinos and gamma rays. 

SBGs are observed in gamma rays. Fermi-LAT detected about a dozen in the GeV domain \citep{Abdo_2010}.
Their gamma-ray luminosity correlates with infrared luminosity, and hence with star-formation rate, linking star formation, cosmic-ray acceleration and interactions~\citep{Kornecki2020,Ajello2020,Kornecki2022}.
While detection in the GeV domain is now commonly expected, only the nearest ($d\lesssim 5 \, \rm Mpc$) and most active M82 \citep{Veritas2025} and NGC~253 \citep{HESS2018} are detected by Cherenkov telescopes at TeV energies; more distant sources remain undetected \citep{HESS_Seyfert2026}. Therefore, they present challenges for future facilities \citep{Kornecki2025,ASTRI_2022,LACT2025}.
Their flux level combined with unfavorable sky locations currently make them challenging sources for IceCube, which observes them only as tiny excesses at the $\lesssim 1 \sigma$ level \citep{IceCube2025}.  
Interestingly, over the last decade, SBGs have also become candidate hosts for the sources of ultra-high-energy cosmic rays (UHECRs) as a result of anisotropy measurements \citep{Auger2018,Auger_2022,TAHotspot2014}. 
However, at present, such an anisotropy still has not reached the $5 \sigma$ level and it is somewhat affected by the presence of Seyfert galaxies in the starburst population considered.  

\subsection{Starburst nuclei}

The intense activity characterizing star-forming regions results in a large number of potential particle acceleration sites that are expected to scale in number with the star formation rate. 
This makes SBNi powerful cosmic-ray factories from which high-energy emission resulting from $pp$ interactions on the abundant gas reservoirs can be expected \citep{Paglione2012,Torres2004,de_Cea_del_Pozo2009,Rephaeli_2010,Lacki2011}.

The interstellar medium (ISM) of SBNi strongly differs from the one observed in quiescent galaxies. 
Typical environmental properties are: high gas density, $n_{\rm ISM} \gtrsim 10^2 \, \rm cm^{-3}$; strong magnetic fields, $B \gtrsim 10^2 \, \mu \rm G$; intense photon fields, $U_{\rm RAD} \gtrsim 10^3 \, \rm eV \, cm^{-3}$ \citep[see e.g.][]{Kennicutt1998,Thompson2006,Westmoquette2009}. 
In addition, intense starburst activity is also likely to result in an extreme level of turbulence.
While the high turbulence level can increase the cosmic-ray confinement time, the extreme parameters of the ISM can make the interactions of cosmic rays more likely than their escape. 
SBNi are thus promising cosmic calorimeters, namely environments where most of the accelerated particles are unlikely to escape. 

Particle transport and non-thermal emission from SBNi were studied assuming negligible diffusive escape of cosmic rays \citep{Yoast-Hull2013,Yoast-Hull2014}. 
A characterization of diffusion properties and their multimessenger implications was performed in \cite{Peretti2019}, where the possibility of achieving calorimetric conditions in SBNi was particularly analyzed. 
A general picture has thus emerged in which advection and $pp$ interactions regulate CR transport in SBNi, producing hard gamma-ray spectra \citep[$\alpha\approx2.2$;][]{Ajello2020}.
Such advection-loss scenario was challenged by \cite{Krumholz2020}, where it was argued that advection should be negligible since the starburst ISM should be dominated by the neutral medium, while only the hot medium is the one advected away. 
In this context, the proposed dominant escape mechanism was diffusion, which was inferred to be energy-independent up to the TeV domain as a result of the competition among streaming instabilities and ion-neutral damping. 

No consensus has emerged between these transport scenarios: depending on diffusion, the neutrino spectrum may either soften above $\sim 10$ TeV or remain hard, thereby potentially probing the underlying cosmic-ray transport.
At these energies, gamma-ray observations alone may prove insufficient, as $\gamma\gamma$ absorption due to interactions with starburst far-infrared photons and extragalactic background light can significantly affect the observed spectrum.
A further source of uncertainty concerns the maximum energy attainable by the dominant class of accelerators, as a low maximum energy could also induce a softening in the resulting neutrino spectrum \citep{Peretti2020,Ambrosone2021}. 
Future high-energy neutrino observations may therefore provide a crucial, complementary probe to shed light on the transport properties and sources of cosmic rays in SBGs, and consequently their role for the isotropic diffuse flux.
Interestingly, if starburst nuclei host the sources of UHECRs, a powerful neutrino signal should be expected resulting from the disintegration of heavy nuclei \citep{Condorelli2023}.

\subsection{Starburst winds}

%%%%%%%%%%%%%%%%%%%%%%%%%%%%%%%%%%%%%%%%%%%%%%%%%%%%%%%%%
\begin{figure}[t]
\begin{center}
\includegraphics[width=0.8\textwidth]{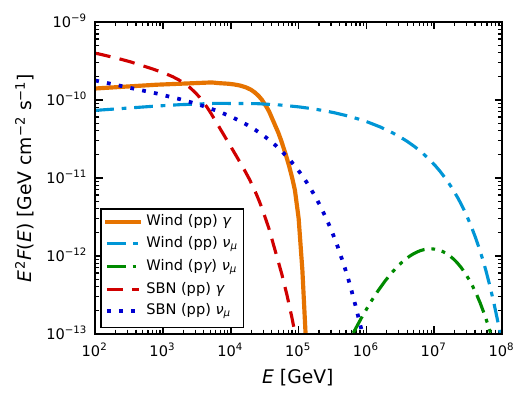}
\end{center}
\caption{Gamma-ray and muon-neutrino ($\nu_\mu + \bar{\nu}_\mu$) spectra from pp interactions in a
starburst nucleus (SBN; dashed red, dotted blue) and in its wind (solid orange, dot-dashed light blue),
plus p$\gamma$ neutrinos from the wind bubble (dash-dot-dotted green). Spectra from \citet{Peretti2022}
for $v_\infty = 3000$~km\,s$^{-1}$, $\dot{M} = 10\,M_\odot\,{\rm yr}^{-1}$ and a distance of
3.9~Mpc, including EBL absorption \citep{Franceschini2017}. The SBN follows \citet{Peretti2019}: injection $\propto p^{-4.2}$
up to $\lesssim 1$~PeV, $\mathcal{R}_{\rm SN} = 0.05$~yr$^{-1}$, $n_{\rm ISM} = 175$~cm$^{-3}$.}
\label{fig:sbg}
\end{figure}
%%%%%%%%%%%%%%%%%%%%%%%%%%%%%%%%%%%%%%%%%%%%%%%%%%%%%%%%%%%

The intense star-forming activity in SBNi can launch fast outflows extending for many kiloparsecs into their galactic halos. In the seminal spherically symmetric model presented by \cite{Chevalier1985}, the highly pressurized plasma expands and accelerates throughout the starburst region, becoming supersonic beyond the outer boundary of the wind injection zone with typical terminal velocities of $\sim 10^3 \, \rm km \, s^{-1}$. The interaction with the ambient medium leads to the formation of the typical features of a wind-blown bubble: an outer forward shock and an inner termination (reverse) shock where the freely expanding wind is decelerated \citep{Weaver1977}.
X-ray observations and numerical simulations have revealed a variety of complex outflow structures, but have generally confirmed the presence of strong shocks in these winds \citep{Strickland2000,Strickland2002,Heckman2017,Meliani2024}.

Given the typical galactic halo temperatures ($T_h\gtrsim 10^6 K$) the Mach number expected at forward shocks might not be sufficient to guarantee strong shock jump conditions. 
On the other hand, the wind termination shock \citep{Peretti2022,Carulli2024} and other internal shocks \citep{Romero2018,Muller2020} can provide much more favorable conditions for particle acceleration. 
In the starburst wind environment, gamma-ray and neutrino production would then be the result of $pp$ interactions, making them potentially observable thanks to the large volume of these regions, despite their low gas density, $n_w \lesssim 10^{-2} \, \rm cm^{-3}$. 
Clearly, given their large size and distance from the galaxy, starburst winds are expected to be optically thin to $\gamma\gamma$ absorption. 
Fig.~\ref{fig:sbg} compares multimessenger emission models of SBNi and winds.

The contribution of starburst-driven winds to the UHECR flux remains an open question. The Hillas criterion ($r_L\lesssim R$, where $r_L$ is the Larmor radius and $R$ the typical size) indicates that the large sizes and magnetic fields associated with these outflows could, in optimistic conditions, allow particles to reach the highest observed energies \citep{Anchordoqui2018}. However, more conservative realizations of wind properties make reaching the EeV domain challenging \citep{Romero2018,Peretti2022}. 
An interesting alternative scenario proposes that UHECRs from past activity phases of jetted radio galaxies, such as Centaurus A \citep{Matthews2019}, are scattered in nearby SBG halos \citep{Bell2022}, producing delayed echoes that may contribute to the observed anisotropy \citep{Taylor2023}.

\section{Non-jetted Active Galactic Nuclei}
\label{Sec: AGN}

AGN are among the most powerful and luminous persistent sources in the Universe, powered by accretion onto supermassive black holes. 
The energy released by AGN is manifested through electromagnetic radiation and, often, powerful outflows, with about $10\%$ of all AGN launching highly relativistic and collimated jets \citep{Padovani2017}. 
Despite their different spectral properties and viewing angles, AGN share common building blocks \citep{Urry-Padovani1995}: a supermassive black hole surrounded by an accretion disk, a hot ($T \sim 10^9 \, \rm K$) corona extending over the innermost tens of gravitational radii, and a dusty parsec-scale torus.
Besides their non-thermal jets, all AGN emit a broadband spectrum of thermal origin dominated by the optical-UV peak of the accretion disk. The hot electrons in the corona up-scatter the accretion disk photons and produce a power-law spectrum extending up to $10^2$ keV \citep{Marconi2004}.  
Finally, the dusty torus absorbs part of the accretion disk radiation and produces a second spectral peak in the infrared \citep{Mullaney2011}.

Although non-jetted AGN are typically dominated by thermal radiation, they can still be characterized by powerful non-thermal features.
Radio emitting subrelativistic and collimated outflows are observed in Seyfert galaxies \citep[see e.g.][]{Gallimore1996,Peretti2026} and the fastest known class of AGN-driven winds, the ultra-fast outflows \citep[UFOs;][]{Tombesi2010,Tombesi2014}, have been recently associated with gamma-ray sources \citep{Ajello2021,Peretti2025_4151}.
Outflows are indeed ubiquitous in AGN and are probed by different tracers. 
Molecular winds are typically observed with velocities from $10^2$ to $10^3 \, \rm km \, s^{-1}$, while UFOs can be as fast as a few tens of percent of the speed of light \citep{Fiore2017}.

The immediate vicinity of the supermassive black hole is another region in AGN where high-energy processes can take place and where neutrino production has been hypothesized \citep{Berezinskii1981}.
The galaxy NGC~1068 was the first nearby object showing a significant neutrino excess over background (in the energy range $\lesssim 10 \, \rm TeV$), at the level of $\sim 4 \sigma$ \citep{IceCube_1068}. 
Such evidence was followed by similar objects (e.g. NGC~4151, CGCG 420-015) with an excess significance of $\sim 3 \sigma$ \citep{IceCube2025_4151,IceCube2025b}. 
Interestingly, the neutrino flux from these objects was not accompanied by comparable gamma-ray luminosity, as expected from standard $pp/p\gamma$ scenarios in an optically thin environment \citep{MAGIC2019,MAGIC2025}. 
This led to the conclusion that particle acceleration and interactions should have taken place in a gamma-ray opaque environment, consequently near or inside the corona \citep{Murase_2022ApJL,Padovani2024a}. These findings were followed by stacking analyses that provided further evidence that some of these sources are bright neutrino emitters in the TeV domain, although not all sources seem to behave similarly \citep{Ambrosone_Stacking,IceCube2026_Sey}.  

\subsection{AGN Nearest Neighborhoods}

AGN cores were postulated to be potential neutrino sources in pioneering works in the late 1970s \citep{Berezinsky_1977,Silberberg_1979,Eichler_1979}, while in \cite{Berezinskii1981} the idea of an AGN core, or \textit{cocoon}, acting as a neutrino-bright source with high gamma-ray opacity was introduced.  
The first indications of an excess from NGC~1068 \citep{IceCube2020} triggered renewed interest in these cocoons, which were identified with AGN coronae. This prompted phenomenological works studying diffusive shock acceleration \citep{Inoue2020} and stochastic proton acceleration on magnetized turbulence \citep{Murase2020} in these regions.
Particle acceleration in coronae resulting from non-resonant interactions with strong turbulence was explored in detail in \cite{Fiorillo2024_Turb}.
In \cite{Lemoine2025} a turbulent non-resonant scenario was also investigated with particular focus on the implications of intermittency within the turbulent cascade, and including the impact of shear re-acceleration and particle back-reaction on the plasma. Finally, multimessenger implications of turbulence were explored in depth in \cite{LeBihan2026}.
Diffusive shock acceleration was further investigated in a two-zone model scenario accounting for a successful wind impacting the torus and a failed wind working as a particle accelerator near the coronal region \citep{Inoue_susumu_2022}.
A first phenomenological attempt to explore magnetic reconnection as the acceleration mechanism in AGN coronae was presented in \cite{Kheirandish_2021} whereas, in \cite{Fiorillo2024_Rec} and \cite{Karavola2025_Rec_diff_sources} an approach inspired by recent results in particle-in-cell simulations on relativistic magnetic reconnection was followed. \cite{Mbarek2024} studied a combination of injection due to reconnection followed by second-order re-acceleration. Finally, in \cite{Passos-Reis2026} turbulence-driven reconnection was explored. 

Despite the variety of acceleration mechanisms explored, identifying the dominant process in AGN coronae or their nearest neighborhoods remains extremely challenging as most of the models behave calorimetrically. 
Diffusive shock acceleration requires strong shocks, whose formation and efficiency may be limited by the high Alfven and sound speed associated with the hot and magnetized coronal plasma. While shocks may still develop in the presence of sufficiently fast outflows or through interactions with the surrounding torus, the resulting proton spectra and acceleration efficiencies remain important uncertainties. In particular, relatively soft proton spectra ($N(E)\sim E^{-2}-E^{-2.5}$) may require substantial non-thermal power to account for the observed neutrino luminosities.
Conversely, stochastic acceleration and magnetic reconnection can potentially produce harder particle distributions $N(E)\sim E^{-1}$, alleviating energetic requirements. 
However, the resulting spectra strongly depend on the underlying plasma conditions and acceleration regime, and no clear observational criterion has yet emerged to unambiguously distinguish between these scenarios, as in simplified one-zone models both produce similar observable cascade signatures in the MeV domain while being highly opaque to GeV and TeV photons. MeV missions such as COSI, combined with spatially resolved modeling, may help distinguish between these scenarios. 

\subsection{AGN Outflows}

Outflows and jets are the most iconic feedback of AGN activity that can be powered by radiation pressure, magnetic forces and radiative heating. 
In non-jetted AGN, despite the dominance of thermal emission in their overall energy output, outflows can carry substantial kinetic power, which can be transferred to particle acceleration at shocks and other dissipation sites. 
In general, unless the ambient configuration or a specific launching mechanism forces the wind to expand with a small opening angle, these winds are not expected to be qualitatively dissimilar from other wind bubbles, featuring an outer forward shock and an inner wind termination shock \citep{FG2012}. 

%%%%%%%%%%%%%%%%%%%
\begin{figure}[t]
\begin{center}
\includegraphics[width=0.8\textwidth]{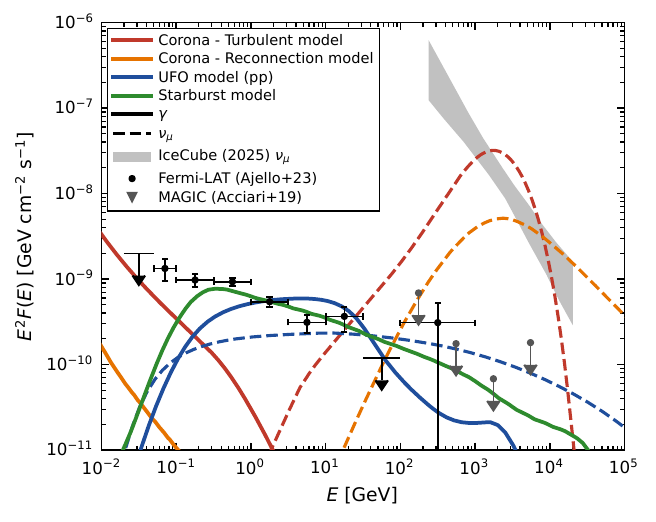}
\end{center}
\caption{Gamma-ray (solid) and muon-neutrino ($\nu_\mu + \bar{\nu}_\mu$; dashed) models for NGC~1068
compared with data: turbulent corona \citep[red;][]{Testagrossa2026}, relativistic magnetic
reconnection in the corona \citep[orange;][]{Fiorillo2024_Rec}, pp interactions in the shocked ambient
medium of an ultra-fast outflow \citep[UFO; blue;][]{Peretti2023UFO} and upper edge of the starburst
model of \citet{Ajello-Murase2023} (green). Data: Fermi-LAT points and upper limits
\citep[black;][]{Ajello-Murase2023}, MAGIC upper limits \citep[dark gray;][]{MAGIC2019} and IceCube power-law fit
\citep[light gray band;][]{IceCube2025b}. All-flavor neutrino fluxes are divided by three; the reconnection
model is rescaled to a distance of 10.1~Mpc.}
\label{fig:ngc1068}
\end{figure}
%%%%%%%%%%%%%%%%%%%

AGN outflows are traced by different indicators and at different scales from the central engine. 
At $10^2-10^3 \, \rm pc$ distance from the black hole molecular winds \citep{Garcia-Burillo2014,Lamastra2016,Lamastra2019} and subrelativistic radio jets \citep{Gallimore1996,Lenain2010,Salvatore2024} expand fast enough in the host ISM to develop shocks potentially leading to diffusive shock acceleration. 
At pc and sub-pc scales UFOs can also energize particles via diffusive shock acceleration both at their wind termination shocks \citep{Peretti2023UFO} and forward shocks allowing for gamma-ray and high-energy neutrino production as a result of $pp$ interactions with the swept-up gas \citep{Sakai2026,LeNagat-Neher2026}.
$p\gamma$ interactions with the optical-UV field can produce a high flux of neutrinos with absorbed gamma-ray counterpart in the multi-PeV domain \citep{Peretti2023UFO}.
It is worth noticing that the high velocity of these mildly relativistic winds could lead to the acceleration of cosmic rays up to EeV energies \citep{Wang2017,Peretti2023UFO,Peretti2026,Ehlert2025}.
In the latter scenario, $p\gamma$ interactions with infrared photons from the torus might become dominant.  
These winds could be partially opaque to gamma rays depending on the distance from the central engine. In particular, at pc scales, while the system could be opaque to TeV photons due to the IR torus field, it would be transparent to GeV photons as the coronal and disk field intensity decreases as the inverse square of the distance. Clearly, outflows at smaller scales could be more opaque but unlikely to be steady in time.

Diffusive shock acceleration is thus the most studied acceleration mechanism in AGN outflows, whereas in collimated jets, other mechanisms such as shear, recollimation, turbulence and reconnection are also considered \citep{Matthews2020}.  
Regardless of the acceleration site---either at the outer forward shocks or within the wind structure---gamma-ray and high-energy neutrino production can take place either via $pp$ or $p\gamma$ processes. 
In particular, the latter can be expected to dominate above the PeV domain, while $pp$ interactions with the shocked ambient medium are expected to dominate at sub-PeV energies. The transition between the two regimes may occur at different energies, as it depends on the ambient gas density, shock radius, and disk/torus radiation field. Finally, depending on shell evaporation, different spectral slopes can arise from particle transport within the wind structure.
Fig.~\ref{fig:ngc1068} compares multimessenger models of NGC~1068 corona, UFO and starburst with data.

\section{Discussion and Conclusions}
\label{Sec: CONC}

This manuscript reviews starburst galaxies (SBGs) and non-jetted active galactic nuclei (AGN) as potential cosmic-ray factories and sources of high-energy neutrinos and photons, which can coexist in composite systems such as NGC 1068 \citep{Eichmann2022,Ajello-Murase2023,Padovani2024a}. In SBGs, galactic accelerators and galactic-wind shocks can power hadronic emission through proton-proton interactions, with the latter potentially accelerating particles up to $\sim 10^2$ PeV. In non-jetted AGN, acceleration near the supermassive black hole can drive hadronic and photohadronic neutrino production, with gamma rays reprocessed into the MeV domain, while shocks in AGN outflows can accelerate particles up to EeV energies and produce neutrinos through hadronic and photohadronic interactions; gamma-ray absorption can become significant above $\sim 10^2$ GeV.

Table~\ref{Tab} summarizes the main physical properties of the acceleration environments discussed in this review, including their characteristic spatial scales, magnetic field, acceleration mechanisms, dominant hadronic interaction channels, the energy range where high gamma-ray opacity can be expected, and typical maximum neutrino energies.

\begin{table*}
\centering
\caption{Main properties of the particle-acceleration environments discussed in this review.}
\label{tab:environments}
%\footnotesize
\small 
\setlength{\tabcolsep}{4pt}
\begin{tabular}{@{}lcccccc@{}}
\hline
Region & Size & $B$ & Acceleration & Channel & $\tau_{\gamma\gamma}\gtrsim 1$ & $E_{\nu,\max}$ \\
\hline
SBNi & $10^{-1}-1$ kpc & $\gtrsim 10^2\,\mu$G & DSA$^\dagger$, \ldots & $pp$ & $\gtrsim$ 10 TeV & $\gtrsim 10^2$ TeV \\
SBG wind & $1-10$ kpc & $1-10^2\,\mu$G & DSA at shocks & $pp$ & Transparent & $\sim 10$ PeV \\
AGN core & $10-10^2\,R_{\rm g}$ & $10-10^4$ G & Turbulence, reconnection & $pp$, $p\gamma$ & $\gtrsim 10^2$ MeV & $\lesssim 10^2$ TeV \\
AGN wind & Sub-pc$-$kpc & $10^{-5}-10^2$ G & DSA at shocks & $pp$, $p\gamma$ & $\gtrsim 10^2$ GeV & $\sim 10^2$ PeV \\
\hline
\end{tabular}
\footnotesize
\\
The quoted gamma-ray absorption ranges are indicative and model-dependent. Maximum neutrino energies likewise reflect representative, model-dependent scenarios rather than universal limits. In particular, acceleration in starburst nuclei remains poorly constrained; we assume an efficiency at least comparable to that of Galactic accelerators. The wide range of magnetic field strengths in AGN outflows reflects the large range of spatial scales they span, from sub-pc to kpc. $R_g$ denotes the gravitational radius.
$^\dagger$Likely operating at multiple sites (e.g. supernova remnants, stellar winds, superbubbles); other mechanisms, such as reconnection at compact sources or stochastic acceleration in the turbulent interstellar medium, may contribute.
\label{Tab}
\end{table*}

Despite the impressive progress of the last decades, several questions should be addressed to better characterize SBGs and AGN as neutrino sources. 
\begin{enumerate}
    \item What are the main particle accelerators in SBGs and what is the maximum energy to which particles can be accelerated in these sources?
    \item What is the nature and the energy-dependence of the diffusion coefficient in starburst environments up to and beyond the PeV domain?
    \item What are the acceleration mechanisms at work in the immediate surroundings of AGN?
    \item What are the confinement conditions of cosmic rays near AGN?
    \item What is the maximum energy in starburst and AGN winds and to what extent suppressed diffusion can enhance hadronic interactions?
    \item How can we disentangle the contributions of starburst and AGN activity in composite systems? 
\end{enumerate}

Upcoming neutrino telescopes \citep[e.g. IceCube-Gen2, Km3NeT/ARCA, TRIDENT, P-ONE, HUNT;][]{IceCube_Gen2,KM3NeT_paper2016,TRIDENT2023,P-ONE2020,Chen2026HUNT} complemented by gamma-ray observatories such as the CTAO~\citep{CTAO2019}, ASTRI Mini-Array~\citep{ASTRI_2022}, and LACT \citep{LACT2025} in the TeV domain and MeV instruments such as COSI \citep{Tomsick2024_COSI} will provide new fundamental hints. 
However, theoretical progress will be essential to guide and interpret increasingly detailed observational datasets. In particular, a key step forward should be the development of models that account for the spatial complexity of these sources and allow for a possible spatial offset between particle acceleration and interaction regions.

%TC:ignore

\section*{Conflict of Interest Statement}

The author declare that the research was conducted in the absence of any commercial or financial relationships that could be construed as a potential conflict of interest.

\section*{Author Contributions}

EP conceived and structured the work, performed the literature review, and wrote the manuscript. The author approved the final version and takes full responsibility for the content of the work.

\section*{Funding}

EP acknowledges economic support from INAF through “Assegni di ricerca per progetti di ricerca relativi a CTA e precursori”.

\section*{Acknowledgments}
Part of this work was carried out at the APC Laboratory, whose hospitality EP gratefully acknowledges.
EP is grateful to M. Ahlers, A. Ambrosone, M. Cerruti, B. Le Nagat Neher and V. Vecchiotti for valuable comments on the draft. 
EP acknowledges also the valuable comments of the referee and the editor helping to improve the quality of the manuscript.

\section*{Data Availability Statement}
No dataset was generated in this study.

%TC:endignore

%\bibliographystyle{Frontiers-Harvard} 
%\bibliographystyle{plainnat}
\bibliographystyle{mnras}
\bibliography{AAA_Main_bib}

@ARTICLE{IceCube2013_Discovery,
       author = {{IceCube Collaboration}},
        title = "{Evidence for High-Energy Extraterrestrial Neutrinos at the IceCube Detector}",
      journal = {Science},
         year = 2013,
        month = nov,
       volume = {342},
       number = {6161},
          eid = {1242856},
        pages = {1242856},
          doi = {10.1126/science.1242856},
archivePrefix = {arXiv},
       eprint = {1311.5238},
 primaryClass = {astro-ph.HE},
       adsurl = {https://ui.adsabs.harvard.edu/abs/2013Sci...342E...1I}
}

@ARTICLE{Ahlers2018_Window,
       author = {{Ahlers}, Markus and {Halzen}, Francis},
        title = "{Opening a new window onto the universe with IceCube}",
      journal = {Progress in Particle and Nuclear Physics},
         year = 2018,
        month = sep,
       volume = {102},
        pages = {73-88},
          doi = {10.1016/j.ppnp.2018.05.001},
archivePrefix = {arXiv},
       eprint = {1805.11112},
 primaryClass = {astro-ph.HE},
       adsurl = {https://ui.adsabs.harvard.edu/abs/2018PrPNP.102...73A}
}

@ARTICLE{IceCube_paper2017,
       author = {{Aartsen}, M.~G. and {Ackermann}, M. and {Adams}, J. and {Aguilar}, J.~A. and {Ahlers}, M. and {Ahrens}, M. and {Altmann}, D. and {Andeen}, K. and {Anderson}, T. and {Ansseau}, I. and {Anton}, G. and {Archinger}, M. and {Arg{\"u}elles}, C. and {Auer}, R. and {Auffenberg}, J. and {Axani}, S. and {Baccus}, J. and {Bai}, X. and {Barnet}, S. and {Barwick}, S.~W. and {Baum}, V. and {Bay}, R. and {Beattie}, K. and {Beatty}, J.~J. and {Becker Tjus}, J. and {Becker}, K.-H. and {Bendfelt}, T. and {BenZvi}, S. and {Berley}, D. and {Bernardini}, E. and {Bernhard}, A. and {Besson}, D.~Z. and {Binder}, G. and {Bindig}, D. and {Bissok}, M. and {Blaufuss}, E. and {Blot}, S. and {Boersma}, D. and {Bohm}, C. and {B{\"o}rner}, M. and {Bos}, F. and {Bose}, D. and {B{\"o}ser}, S. and {Botner}, O. and {Bouchta}, A. and {Braun}, J. and {Brayeur}, L. and {Bretz}, H.-P. and {Bron}, S. and {Burgman}, A. and {Burreson}, C. and {Carver}, T. and {Casier}, M. and {Cheung}, E. and {Chirkin}, D. and {Christov}, A. and {Clark}, K. and {Classen}, L. and {Coenders}, S. and {Collin}, G.~H. and {Conrad}, J.~M. and {Cowen}, D.~F. and {Cross}, R. and {Day}, C. and {Day}, M. and {de Andr{\'e}}, J.~P.~A.~M. and {De Clercq}, C. and {del Pino Rosendo}, E. and {Dembinski}, H. and {De Ridder}, S. and {Descamps}, F. and {Desiati}, P. and {de Vries}, K.~D. and {de Wasseige}, G. and {de With}, M. and {DeYoung}, T. and D{\'i}az-V{\'e}lez, J.~C. and {di Lorenzo}, V. and {Dujmovic}, H. and {Dumm}, J.~P. and {Dunkman}, M. and {Eberhardt}, B. and {Edwards}, W.~R. and {Ehrhardt}, T. and {Eichmann}, B. and {Eller}, P. and {Euler}, S. and {Evenson}, P.~A. and {Fahey}, S. and {Fazely}, A.~R. and {Feintzeig}, J. and {Felde}, J. and {Filimonov}, K. and {Finley}, C. and {Flis}, S. and {F{\"o}sig}, C.-C. and {Franckowiak}, A. and {Fr{\`e}re}, M. and {Friedman}, E. and {Fuchs}, T. and {Gaisser}, T.~K. and {Gallagher}, J. and {Gerhardt}, L. and {Ghorbani}, K. and {Giang}, W. and {Gladstone}, L. and {Glauch}, T. and {Glowacki}, D. and {Gl{\"u}senkamp}, T. and {Goldschmidt}, A. and {Gonzalez}, J.~G. and {Grant}, D. and {Griffith}, Z. and {Gustafsson}, L. and {Haack}, C. and {Hallgren}, A. and {Halzen}, F. and {Hansen}, E. and {Hansmann}, T. and {Hanson}, K. and {Haugen}, J. and {Hebecker}, D. and {Heereman}, D. and {Helbing}, K. and {Hellauer}, R. and {Heller}, R. and {Hickford}, S. and {Hignight}, J. and {Hill}, G.~C. and {Hoffman}, K.~D. and {Hoffmann}, R. and {Hoshina}, K. and {Huang}, F. and {Huber}, M. and {Hulth}, P.~O. and {Hultqvist}, K. and {In}, S. and {Inaba}, M. and {Ishihara}, A. and {Jacobi}, E. and {Jacobsen}, J. and {Japaridze}, G.~S. and {Jeong}, M. and {Jero}, K. and {Jones}, A. and {Jones}, B.~J.~P. and {Joseph}, J. and {Kang}, W. and {Kappes}, A. and {Karg}, T. and {Karle}, A. and {Katz}, U. and {Kauer}, M. and {Keivani}, A. and {Kelley}, J.~L. and {Kemp}, J. and {Kheirandish}, A. and {Kim}, J. and {Kim}, M. and {Kintscher}, T. and {Kiryluk}, J. and {Kitamura}, N. and {Kittler}, T. and {Klein}, S.~R. and {Kleinfelder}, S. and {Kleist}, M. and {Kohnen}, G. and {Koirala}, R. and {Kolanoski}, H. and {Konietz}, R. and {K{\"o}pke}, L. and {Kopper}, C. and {Kopper}, S. and {Koskinen}, D.~J. and {Kowalski}, M. and {Krasberg}, M. and {Krings}, K. and {Kroll}, M. and {Kr{\"u}ckl}, G. and {Kr{\"u}ger}, C. and {Kunnen}, J. and {Kunwar}, S. and {Kurahashi}, N. and {Kuwabara}, T. and {Labare}, M. and {Laihem}, K. and {Landsman}, H. and {Lanfranchi}, J.~L. and {Larson}, M.~J. and {Lauber}, F. and {Laundrie}, A. and {Lennarz}, D. and {Leich}, H. and {Lesiak-Bzdak}, M. and {Leuermann}, M. and {Lu}, L. and {Ludwig}, J. and {L{\"u}nemann}, J. and {Mackenzie}, C. and {Madsen}, J.},
        title = "{The IceCube Neutrino Observatory: instrumentation and online systems}",
      journal = {Journal of Instrumentation},
         year = 2017,
        month = mar,
       volume = {12},
       number = {3},
        pages = {P03012},
          doi = {10.1088/1748-0221/12/03/P03012},
archivePrefix = {arXiv},
       eprint = {1612.05093},
 primaryClass = {astro-ph.IM},
       adsurl = {https://ui.adsabs.harvard.edu/abs/2017JInst..12P3012A}
}

@ARTICLE{KM3NeT_paper2016,
       author = {{Adri{\'a}n-Mart{\'\i}nez}, S. and {Ageron}, M. and {Aharonian}, F. and {Aiello}, S. and {Albert}, A. and {Ameli}, F. and {Anassontzis}, E. and {Andre}, M. and {Androulakis}, G. and {Anghinolfi}, M. and {Anton}, G. and {Ardid}, M. and {Avgitas}, T. and {Barbarino}, G. and {Barbarito}, E. and {Baret}, B. and {Barrios-Mart{\'\i}}, J. and {Belhorma}, B. and {Belias}, A. and {Berbee}, E. and {van den Berg}, A. and {Bertin}, V. and {Beurthey}, S. and {van Beveren}, V. and {Beverini}, N. and {Biagi}, S. and {Biagioni}, A. and {Billault}, M. and {Bond{\`\i}}, M. and {Bormuth}, R. and {Bouhadef}, B. and {Bourlis}, G. and {Bourret}, S. and {Boutonnet}, C. and {Bouwhuis}, M. and {Bozza}, C. and {Bruijn}, R. and {Brunner}, J. and {Buis}, E. and {Busto}, J. and {Cacopardo}, G. and {Caillat}, L. and {Calamai}, M. and {Calvo}, D. and {Capone}, A. and {Caramete}, L. and {Cecchini}, S. and {Celli}, S. and {Champion}, C. and {Cherkaoui El Moursli}, R. and {Cherubini}, S. and {Chiarusi}, T. and {Circella}, M. and {Classen}, L. and {Cocimano}, R. and {Coelho}, J.~A.~B. and {Coleiro}, A. and {Colonges}, S. and {Coniglione}, R. and {Cordelli}, M. and {Cosquer}, A. and {Coyle}, P. and {Creusot}, A. and {Cuttone}, G. and {D'Amico}, A. and {De Bonis}, G. and {De Rosa}, G. and {De Sio}, C. and {Di Capua}, F. and {Di Palma}, I. and {D{\'\i}az Garc{\'\i}a}, A.~F. and {Distefano}, C. and {Donzaud}, C. and {Dornic}, D. and {Dorosti-Hasankiadeh}, Q. and {Drakopoulou}, E. and {Drouhin}, D. and {Drury}, L. and {Durocher}, M. and {Eberl}, T. and {Eichie}, S. and {van Eijk}, D. and {El Bojaddaini}, I. and {El Khayati}, N. and {Elsaesser}, D. and {Enzenh{\"o}fer}, A. and {Fassi}, F. and {Favali}, P. and {Fermani}, P. and {Ferrara}, G. and {Filippidis}, C. and {Frascadore}, G. and {Fusco}, L.~A. and {Gal}, T. and {Galat{\`a}}, S. and {Garufi}, F. and {Gay}, P. and {Gebyehu}, M. and {Giordano}, V. and {Gizani}, N. and {Gracia}, R. and {Graf}, K. and {Gr{\'e}goire}, T. and {Grella}, G. and {Habel}, R. and {Hallmann}, S. and {van Haren}, H. and {Harissopulos}, S. and {Heid}, T. and {Heijboer}, A. and {Heine}, E. and {Henry}, S. and {Hern{\'a}ndez-Rey}, J.~J. and {Hevinga}, M. and {Hofest{\"a}dt}, J. and {Hugon}, C.~M.~F. and {Illuminati}, G. and {James}, C.~W. and {Jansweijer}, P. and {Jongen}, M. and {de Jong}, M. and {Kadler}, M. and {Kalekin}, O. and {Kappes}, A. and {Katz}, U.~F. and {Keller}, P. and {Kieft}, G. and {Kie{\ss}ling}, D. and {Koffeman}, E.~N. and {Kooijman}, P. and {Kouchner}, A. and {Kulikovskiy}, V. and {Lahmann}, R. and {Lamare}, P. and {Leisos}, A. and {Leonora}, E. and {Clark}, M. Lindsey and {Liolios}, A. and {Llorens Alvarez}, C.~D. and {Lo Presti}, D. and {L{\"o}hner}, H. and {Lonardo}, A. and {Lotze}, M. and {Loucatos}, S. and {Maccioni}, E. and {Mannheim}, K. and {Margiotta}, A. and {Marinelli}, A. and {Mari{\textcommabelow s}}, O. and {Markou}, C. and {Mart{\'\i}nez-Mora}, J.~A. and {Martini}, A. and {Mele}, R. and {Melis}, K.~W. and {Michael}, T. and {Migliozzi}, P. and {Migneco}, E. and {Mijakowski}, P. and {Miraglia}, A. and {Mollo}, C.~M. and {Mongelli}, M. and {Morganti}, M. and {Moussa}, A. and {Musico}, P. and {Musumeci}, M. and {Navas}, S. and {Nicolau}, C.~A. and {Olcina}, I. and {Olivetto}, C. and {Orlando}, A. and {Papaikonomou}, A. and {Papaleo}, R. and {P{\u{a}}v{\u{a}}la{\textcommabelow s}}, G.~E. and {Peek}, H. and {Pellegrino}, C. and {Perrina}, C. and {Pfutzner}, M. and {Piattelli}, P. and {Pikounis}, K. and {Poma}, G.~E. and {Popa}, V. and {Pradier}, T. and {Pratolongo}, F. and {P{\"u}hlhofer}, G. and {Pulvirenti}, S. and {Quinn}, L. and {Racca}, C. and {Raffaelli}, F. and {Randazzo}, N. and {Rapidis}, P. and {Razis}, P. and {Real}, D. and {Resvanis}, L. and {Reubelt}, J. and {Riccobene}, G. and {Rossi}, C. and {Rovelli}, A. and {Salda{\~n}a}, M. and {Salvadori}, I. and {Samtleben}, D.~F.~E.},
        title = "{Letter of intent for KM3NeT 2.0}",
      journal = {Journal of Physics G Nuclear Physics},
         year = 2016,
        month = aug,
       volume = {43},
       number = {8},
          eid = {084001},
        pages = {084001},
          doi = {10.1088/0954-3899/43/8/084001},
archivePrefix = {arXiv},
       eprint = {1601.07459},
 primaryClass = {astro-ph.IM},
       adsurl = {https://ui.adsabs.harvard.edu/abs/2016JPhG...43h4001A}
}

@ARTICLE{ANTARES_paper2011,
       author = {{Ageron}, M. and {Aguilar}, J.~A. and {Al Samarai}, I. and {Albert}, A. and {Ameli}, F. and {Andr{\'e}}, M. and {Anghinolfi}, M. and {Anton}, G. and {Anvar}, S. and {Ardid}, M. and {Arnaud}, K. and {Aslanides}, E. and {Assis Jesus}, A.~C. and {Astraatmadja}, T. and {Aubert}, J.-J. and {Auer}, R. and {Barbarito}, E. and {Baret}, B. and {Basa}, S. and {Bazzotti}, M. and {Becherini}, Y. and {Beltramelli}, J. and {Bersani}, A. and {Bertin}, V. and {Beurthey}, S. and {Biagi}, S. and {Bigongiari}, C. and {Billault}, M. and {Blaes}, R. and {Bogazzi}, C. and {de Botton}, N. and {Bou-Cabo}, M. and {Boudahef}, B. and {Bouwhuis}, M.~C. and {Brown}, A.~M. and {Brunner}, J. and {Busto}, J. and {Caillat}, L. and {Calzas}, A. and {Camarena}, F. and {Capone}, A. and {Caponetto}, L. and {C{\^a}rloganu}, C. and {Carminati}, G. and {Carmona}, E. and {Carr}, J. and {Carton}, P.~H. and {Cassano}, B. and {Castorina}, E. and {Cecchini}, S. and {Ceres}, A. and {Chaleil}, Th. and {Charvis}, Ph. and {Chauchot}, P. and {Chiarusi}, T. and {Circella}, M. and {Comp{\`e}re}, C. and {Coniglione}, R. and {Coppolani}, X. and {Cosquer}, A. and {Costantini}, H. and {Cottini}, N. and {Coyle}, P. and {Cuneo}, S. and {Curtil}, C. and {D'Amato}, C. and {Damy}, G. and {van Dantzig}, R. and {de Bonis}, G. and {Decock}, G. and {Decowski}, M.~P. and {Dekeyser}, I. and {Delagnes}, E. and {Desages-Ardellier}, F. and {Deschamps}, A. and {Destelle}, J.-J. and {di Maria}, F. and {Dinkespiler}, B. and {Distefano}, C. and {Dominique}, J.-L. and {Donzaud}, C. and {Dornic}, D. and {Dorosti}, Q. and {Drogou}, J.-F. and {Drouhin}, D. and {Druillole}, F. and {Durand}, D. and {Durand}, R. and {Eberl}, T. and {Emanuele}, U. and {Engelen}, J.~J. and {Ernenwein}, J.-P. and {Escoffier}, S. and {Falchini}, E. and {Favard}, S. and {Fehr}, F. and {Feinstein}, F. and {Ferri}, M. and {Ferry}, S. and {Fiorello}, C. and {Flaminio}, V. and {Folger}, F. and {Fritsch}, U. and {Fuda}, J.-L. and {Galat{\'a}}, S. and {Galeotti}, S. and {Gay}, P. and {Gensolen}, F. and {Giacomelli}, G. and {Gojak}, C. and {G{\'o}mez-Gonz{\'a}lez}, J.~P. and {Goret}, Ph. and {Graf}, K. and {Guillard}, G. and {Halladjian}, G. and {Hallewell}, G. and {van Haren}, H. and {Hartmann}, B. and {Heijboer}, A.~J. and {Heine}, E. and {Hello}, Y. and {Henry}, S. and {Hern{\'a}ndez-Rey}, J.~J. and {Herold}, B. and {H{\"o}{\ss}l}, J. and {Hogenbirk}, J. and {Hsu}, C.~C. and {Hubbard}, J.~R. and {Jaquet}, M. and {Jaspers}, M. and {de Jong}, M. and {Jourde}, D. and {Kadler}, M. and {Kalantar-Nayestanaki}, N. and {Kalekin}, O. and {Kappes}, A. and {Karg}, T. and {Karkar}, S. and {Karolak}, M. and {Katz}, U. and {Keller}, P. and {Kestener}, P. and {Kok}, E. and {Kok}, H. and {Kooijman}, P. and {Kopper}, C. and {Kouchner}, A. and {Kretschmer}, W. and {Kruijer}, A. and {Kuch}, S. and {Kulikovskiy}, V. and {Lachartre}, D. and {Lafoux}, H. and {Lagier}, P. and {Lahmann}, R. and {Lahonde-Hamdoun}, C. and {Lamare}, P. and {Lambard}, G. and {Languillat}, J.-C. and {Larosa}, G. and {Lavalle}, J. and {Le Guen}, Y. and {Le Provost}, H. and {Levansuu}, A. and {Lef{\`e}vre}, D. and {Legou}, T. and {Lelaizant}, G. and {L{\'e}v{\'e}que}, C. and {Lim}, G. and {Lo Presti}, D. and {Loehner}, H. and {Loucatos}, S. and {Louis}, F. and {Lucarelli}, F. and {Lyashuk}, V. and {Magnier}, P. and {Mangano}, S. and {Marcel}, A. and {Marcelin}, M. and {Margiotta}, A. and {Martinez-Mora}, J.~A. and {Masullo}, R. and {Maz{\'e}as}, F. and {Mazure}, A. and {Meli}, A. and {Melissas}, M. and {Migneco}, E. and {Mongelli}, M. and {Montaruli}, T. and {Morganti}, M. and {Moscoso}, L. and {Motz}, H. and {Musumeci}, M. and {Naumann}, C. and {Naumann-Godo}, M. and {Neff}, M. and {Niess}, V. and {Nooren}, G.~J.~L. and {Oberski}, J.~E.~J. and {Olivetto}, C.},
        title = "{ANTARES: The first undersea neutrino telescope}",
      journal = {Nuclear Instruments and Methods in Physics Research A},
         year = 2011,
        month = nov,
       volume = {656},
       number = {1},
        pages = {11-38},
          doi = {10.1016/j.nima.2011.06.103},
archivePrefix = {arXiv},
       eprint = {1104.1607},
 primaryClass = {astro-ph.IM},
       adsurl = {https://ui.adsabs.harvard.edu/abs/2011NIMPA.656...11A}
}

@article{BAIKAL_paper1997,
    author = "Belolaptikov, I. A. and others",
    collaboration = "BAIKAL",
    title = "{The Baikal underwater neutrino telescope: Design, performance and first results}",
    reportNumber = "DESY-97-033, BAIKAL-NOTE-97-01",
    doi = "10.1016/S0927-6505(97)00022-4",
    journal = "Astropart. Phys.",
    volume = "7",
    pages = "263--282",
    year = "1997"
}

@ARTICLE{IceCube_Galactic2023,
       author = {{IceCube Collaboration} and {Abbasi}, R. and {Ackermann}, M. and {Adams}, J. and {Aguilar}, J.~A. and {Ahlers}, M. and {Ahrens}, M. and {Alameddine}, J.~M. and {Alves}, A.~A. and {Amin}, N.~M. and {Andeen}, K. and {Anderson}, T. and {Anton}, G. and {Arguelles}, C. and {Ashida}, Y. and {Athanasiadou}, S. and {Axani}, S. and {Bai}, X. and {Balagopal}, V.~A. and {Barwick}, S.~W. and {Basu}, V. and {Baur}, S. and {Bay}, R. and {Beatty}, J.~J. and {Becker}, K.-H. and {Becker Tjus}, J. and {Beise}, J. and {Bellenghi}, C. and {Benda}, S. and {Benzvi}, S. and {Berley}, D. and {Bernardini}, E. and {Besson}, D.~Z. and {Binder}, G. and {Bindig}, D. and {Blaufuss}, E. and {Blot}, S. and {Boddenberg}, M. and {Bontempo}, F. and {Book}, J.~Y. and {Borowka}, J. and {Boser}, S. and {Botner}, O. and {Bottcher}, J. and {Bourbeau}, E. and {Bradascio}, F. and {Braun}, J. and {Brinson}, B. and {Bron}, S. and {Brostean-Kaiser}, J. and {Burley}, R.~T. and {Busse}, R.~S. and {Campana}, M.~A. and {Carnie-Bronca}, E.~G. and {Chen}, C. and {Chen}, Z. and {Chirkin}, D. and {Choi}, K. and {Clark}, B.~A. and {Clark}, K. and {Classen}, L. and {Coleman}, A. and {Collin}, G.~H. and {Connolly}, A. and {Conrad}, J.~M. and {Coppin}, P. and {Correa}, P. and {Cowen}, D.~F. and {Cross}, R. and {Dappen}, C. and {Dave}, P. and {de Clercq}, C. and {Delaunay}, J.~J. and {Delgado Lopez}, D. and {Dembinski}, H. and {Deoskar}, K. and {Desai}, A. and {Desiati}, P. and {de Vries}, K.~D. and {de Wasseige}, G. and {Deyoung}, T. and {Diaz}, A. and {Diaz-Velez}, J.~C. and {Dittmer}, M. and {Dujmovic}, H. and {Dunkman}, M. and {Duvernois}, M.~A. and {Ehrhardt}, T. and {Eller}, P. and {Engel}, R. and {Erpenbeck}, H. and {Evans}, J. and {Evenson}, P.~A. and {Fan}, K.~L. and {Fazely}, A.~R. and {Fedynitch}, A. and {Feigl}, N. and {Fiedlschuster}, S. and {Fienberg}, A.~T. and {Finley}, C. and {Fischer}, L. and {Fox}, D. and {Franckowiak}, A. and {Friedman}, E. and {Fritz}, A. and {Furst}, P. and {Gaisser}, T.~K. and {Gallagher}, J. and {Ganster}, E. and {Garcia}, A. and {Garrappa}, S. and {Gerhardt}, L. and {Ghadimi}, A. and {Glaser}, C. and {Glauch}, T. and {Glusenkamp}, T. and {Goehlke}, N. and {Goldschmidt}, A. and {Gonzalez}, J.~G. and {Goswami}, S. and {Grant}, D. and {Gregoire}, T. and {Griswold}, S. and {Gunther}, C. and {Gutjahr}, P. and {Haack}, C. and {Hallgren}, A. and {Halliday}, R. and {Halve}, L. and {Halzen}, F. and {Ha}, Minh M. and {Hanson}, K. and {Hardin}, J. and {Harnisch}, A.~A. and {Haungs}, A. and {Helbing}, K. and {Henningsen}, F. and {Hettinger}, E.~C. and {Hickford}, S. and {Hignight}, J. and {Hill}, C. and {Hill}, G.~C. and {Hoffman}, K.~D. and {Hoshina}, K. and {Hou}, W. and {Huang}, F. and {Huber}, M. and {Huber}, T. and {Hultqvist}, K. and {Hunnefeld}, M. and {Hussain}, R. and {Hymon}, K. and {in}, S. and {Iovine}, N. and {Ishihara}, A. and {Jansson}, M. and {Japaridze}, G.~S. and {Jeong}, M. and {Jin}, M. and {Jones}, B.~J.~P. and {Kang}, D. and {Kang}, W. and {Kang}, X. and {Kappes}, A. and {Kappesser}, D. and {Kardum}, L. and {Karg}, T. and {Karl}, M. and {Karle}, A. and {Katz}, U. and {Kauer}, M. and {Kellermann}, M. and {Kelley}, J.~L. and {Kheirandish}, A. and {Kin}, K. and {Kiryluk}, J. and {Klein}, S.~R. and {Kochocki}, A. and {Koirala}, R. and {Kolanoski}, H. and {Kontrimas}, T. and {Kopke}, L. and {Kopper}, C. and {Kopper}, S. and {Koskinen}, D.~J. and {Koundal}, P. and {Kovacevich}, M. and {Kowalski}, M. and {Kozynets}, T. and {Krupczak}, E. and {Kun}, E. and {Kurahashi}, N. and {Lad}, N. and {Lagunas Gualda}, C. and {Lanfranchi}, J.~L. and {Larson}, M.~J. and {Lauber}, F. and {Lazar}, J.~P. and {Lee}, J.~W. and {Leonard}, K.},
        title = "{Observation of high-energy neutrinos from the Galactic plane}",
      journal = {Science},
         year = 2023,
        month = jun,
       volume = {380},
       number = {6652},
        pages = {1338-1343},
          doi = {10.1126/science.adc9818},
archivePrefix = {arXiv},
       eprint = {2307.04427},
 primaryClass = {astro-ph.HE},
       adsurl = {https://ui.adsabs.harvard.edu/abs/2023Sci...380.1338I}
}

@ARTICLE{IceCube_Galactic2026,
       author = {{Abbasi}, R. and {Ackermann}, M. and {Adams}, J. and {Aguilar}, J.~A. and {Ahlers}, M. and {Alameddine}, J.~M. and {Ali}, S. and {Amin}, N.~M. and {Andeen}, K. and {Arg{\"u}elles}, C. and {Athanasiadou}, S. and {Axani}, S.~N. and {Babu}, R. and {Bai}, X. and {Balagopal V.}, A. and {Barwick}, S.~W. and {Basu}, V. and {Bay}, R. and {Beatty}, J.~J. and {Becker Tjus}, J. and {Behrens}, P. and {Beise}, J. and {Bellenghi}, C. and {Benkel}, S. and {BenZvi}, S. and {Berley}, D. and {Bernardini}, E. and {Besson}, D.~Z. and {Blaufuss}, E. and {Bloom}, L. and {Blot}, S. and {Bontempo}, F. and {Book Motzkin}, J.~Y. and {Boscolo Meneguolo}, C. and {B{\"o}ser}, S. and {Botner}, O. and {B{\"o}ttcher}, J. and {Braun}, J. and {Brinson}, B. and {Brisson-Tsavoussis}, Z. and {Brusa}, L. and {Burley}, R.~T. and {Butterfield}, D. and {Carloni}, K. and {Carpio}, J. and {Chau}, N. and {Chen}, Y.~C. and {Chen}, Z. and {Chirkin}, D. and {Choi}, S. and {Chubarov}, A. and {Clark}, B.~A. and {Collin}, G.~H. and {Coloma Borja}, D.~A. and {Connolly}, A. and {Conrad}, J.~M. and {Cowen}, D.~F. and {De Clercq}, C. and {DeLaunay}, J.~J. and {Delgado}, D. and {Delmeulle}, T. and {Deng}, S. and {Desiati}, P. and {de Vries}, K.~D. and {de Wasseige}, G. and {DeYoung}, T. and {D'\textbackslashiaz-V{\'e}lez}, J.~C. and {DiKerby}, S. and {Ding}, T. and {Dittmer}, M. and {Domi}, A. and {Draper}, L. and {Dueser}, L. and {Durnford}, D. and {Dutta}, K. and {DuVernois}, M.~A. and {Ehrhardt}, T. and {Eidenschink}, L. and {Eimer}, A. and {Eldridge}, C. and {Eller}, P. and {Ellinger}, E. and {Els{\"a}sser}, D. and {Engel}, R. and {Erpenbeck}, H. and {Esmail}, W. and {Eulig}, S. and {Evans}, J. and {Evenson}, P.~A. and {Fan}, K.~L. and {Fang}, K. and {Farrag}, K. and {Fattorini}, A. and {Fazely}, A.~R. and {Fedynitch}, A. and {Feigl}, N. and {Finley}, C. and {Fox}, D. and {Franckowiak}, A. and {Fukami}, S. and {F{\"u}rst}, P. and {Gallagher}, J. and {Ganster}, E. and {Garcia}, A. and {Garcia}, M. and {Genton}, E. and {Gerhardt}, L. and {Ghadimi}, A. and {Glaser}, C. and {Gl{\"u}senkamp}, T. and {Gonzalez}, J.~G. and {Goswami}, S. and {Granados}, A. and {Grant}, D. and {Gray}, S.~J. and {Griffin}, S. and {Griswold}, S. and {Groth}, K.~M. and {Guevel}, D. and {G{\"u}nther}, C. and {Gutjahr}, P. and {Ha}, C. and {Hallgren}, A. and {Halve}, L. and {Halzen}, F. and {Hamacher}, L. and {Handt}, M. and {Hanson}, K. and {Hardin}, J. and {Harnisch}, A.~A. and {Hatch}, P. and {Haungs}, A. and {H{\"a}u\textbackslashssler}, J. and {Helbing}, K. and {Hellrung}, J. and {Henke}, B. and {Hennig}, L. and {Henningsen}, F. and {Heuermann}, L. and {Hewett}, R. and {Heyer}, N. and {Hickford}, S. and {Hidvegi}, A. and {Hill}, C. and {Hill}, G.~C. and {Hmaid}, R. and {Hoffman}, K.~D. and {Hollnagel}, A. and {Hooper}, D. and {Hori}, S. and {Hoshina}, K. and {Hostert}, M. and {Hou}, W. and {Hrywniak}, M. and {Huber}, T. and {Hultqvist}, K. and {Hymon}, K. and {Ishihara}, A. and {Iwakiri}, W. and {Jacquart}, M. and {Jain}, S. and {Janik}, O. and {Jansson}, M. and {Jin}, M. and {Kamp}, N. and {Kang}, D. and {Kang}, W. and {Kappes}, A. and {Kardum}, L. and {Karg}, T. and {Karle}, A. and {Katil}, A. and {Kauer}, M. and {Kelley}, J.~L. and {Khanal}, M. and {Khatee Zathul}, A. and {Kheirandish}, A. and {Kim}, T. and {Kimku}, H. and {Kirchner}, F. and {Kiryluk}, J. and {Klein}, C. and {Klein}, S.~R. and {Kobayashi}, Y. and {Koch}, S. and {Kochocki}, A. and {Koirala}, R. and {Kolanoski}, H. and {Kontrimas}, T. and {K{\"o}pke}, L. and {Kopper}, C. and {Koskinen}, D.~J. and {Koundal}, P. and {Kowalski}, M. and {Kozynets}, T. and {Kravka}, A. and {Krieger}, N. and {Krishnan}, T. and {Kruiswijk}, K. and {Krupczak}, E.},
        title = "{High-energy neutrino emission from the Milky Way}",
      journal = {arXiv e-prints},
         year = 2026,
        month = jul,
          eid = {arXiv:2607.25966},
        pages = {arXiv:2607.25966},
          doi = {10.48550/arXiv.2607.25966},
archivePrefix = {arXiv},
       eprint = {2607.25966},
 primaryClass = {astro-ph.HE},
       adsurl = {https://ui.adsabs.harvard.edu/abs/2026arXiv260725966A}
}

@ARTICLE{IceCube_blazar2_2022,
       author = {{Abbasi}, R. and {Ackermann}, M. and {Adams}, J. and {Aguilar}, J.~A. and {Ahlers}, M. and {Ahrens}, M. and {Alameddine}, J.~M. and {Alves}, A.~A. and {Amin}, N.~M. and {Andeen}, K. and {Anderson}, T. and {Anton}, G. and {Arg{\"u}elles}, C. and {Ashida}, Y. and {Athanasiadou}, S. and {Axani}, S. and {Bai}, X. and {Balagopal}, V.~A. and {Baricevic}, M. and {Barwick}, S.~W. and {Basu}, V. and {Bay}, R. and {Beatty}, J.~J. and {Becker}, K.-H. and {Tjus}, J. Becker and {Beise}, J. and {Bellenghi}, C. and {Benda}, S. and {BenZvi}, S. and {Berley}, D. and {Bernardini}, E. and {Besson}, D.~Z. and {Binder}, G. and {Bindig}, D. and {Blaufuss}, E. and {Blot}, S. and {Bontempo}, F. and {Book}, J.~Y. and {Borowka}, J. and {B{\"o}ser}, S. and {Botner}, O. and {B{\"o}ttcher}, J. and {Bourbeau}, E. and {Bradascio}, F. and {Braun}, J. and {Brinson}, B. and {Bron}, S. and {Brostean-Kaiser}, J. and {Burley}, R.~T. and {Busse}, R.~S. and {Campana}, M.~A. and {Carnie-Bronca}, E.~G. and {Chen}, C. and {Chen}, Z. and {Chirkin}, D. and {Choi}, K. and {Clark}, B.~A. and {Classen}, L. and {Coleman}, A. and {Collin}, G.~H. and {Connolly}, A. and {Conrad}, J.~M. and {Coppin}, P. and {Correa}, P. and {Cowen}, D.~F. and {Cross}, R. and {Dappen}, C. and {Dave}, P. and {De Clercq}, C. and {DeLaunay}, J.~J. and {Delgado L{\'o}pez}, D. and {Dembinski}, H. and {Deoskar}, K. and {Desai}, A. and {Desiati}, P. and {de Vries}, K.~D. and {de Wasseige}, G. and {DeYoung}, T. and {Diaz}, A. and {D{\'\i}az-V{\'e}lez}, J.~C. and {Dittmer}, M. and {Dujmovic}, H. and {DuVernois}, M.~A. and {Ehrhardt}, T. and {Eller}, P. and {Engel}, R. and {Erpenbeck}, H. and {Evans}, J. and {Evenson}, P.~A. and {Fan}, K.~L. and {Fazely}, A.~R. and {Fedynitch}, A. and {Feigl}, N. and {Fiedlschuster}, S. and {Fienberg}, A.~T. and {Finley}, C. and {Fischer}, L. and {Fox}, D. and {Franckowiak}, A. and {Friedman}, E. and {Fritz}, A. and {F{\"u}rst}, P. and {Gaisser}, T.~K. and {Gallagher}, J. and {Ganster}, E. and {Garcia}, A. and {Garrappa}, S. and {Gerhardt}, L. and {Ghadimi}, A. and {Glaser}, C. and {Glauch}, T. and {Gl{\"u}senkamp}, T. and {Goehlke}, N. and {Gonzalez}, J.~G. and {Goswami}, S. and {Grant}, D. and {Gr{\'e}goire}, T. and {Griswold}, S. and {G{\"u}nther}, C. and {Gutjahr}, P. and {Haack}, C. and {Hallgren}, A. and {Halliday}, R. and {Halve}, L. and {Halzen}, F. and {Hamdaoui}, H. and {Minh}, M. Ha and {Hanson}, K. and {Hardin}, J. and {Harnisch}, A.~A. and {Hatch}, P. and {Haungs}, A. and {Helbing}, K. and {Hellrung}, J. and {Henningsen}, F. and {Hettinger}, E.~C. and {Heuermann}, L. and {Hickford}, S. and {Hignight}, J. and {Hill}, C. and {Hill}, G.~C. and {Hoffman}, K.~D. and {Hoshina}, K. and {Hou}, W. and {Huber}, M. and {Huber}, T. and {Hultqvist}, K. and {H{\"u}nnefeld}, M. and {Hussain}, R. and {Hymon}, K. and {In}, S. and {Iovine}, N. and {Ishihara}, A. and {Jansson}, M. and {Japaridze}, G.~S. and {Jeong}, M. and {Jin}, M. and {Jones}, B.~J.~P. and {Kang}, D. and {Kang}, W. and {Kang}, X. and {Kappes}, A. and {Kappesser}, D. and {Kardum}, L. and {Karg}, T. and {Karl}, M. and {Karle}, A. and {Katz}, U. and {Kauer}, M. and {Kelley}, J.~L. and {Kheirandish}, A. and {Kin}, K. and {Kiryluk}, J. and {Klein}, S.~R. and {Kochocki}, A. and {Koirala}, R. and {Kolanoski}, H. and {Kontrimas}, T. and {K{\"o}pke}, L. and {Kopper}, C. and {Kopper}, S. and {Koskinen}, D.~J. and {Koundal}, P. and {Kovacevich}, M. and {Kowalski}, M. and {Kozynets}, T. and {Krupczak}, E. and {Kun}, E. and {Kurahashi}, N. and {Lad}, N. and {Lagunas Gualda}, C. and {Larson}, M.~J. and {Lauber}, F. and {Lazar}, J.~P. and {Lee}, J.~W. and {Leonard}, K. and {Leszczy{\'n}ska}, A. and {Lincetto}, M. and {Liu}, Q.~R. and {Liubarska}, M.},
        title = "{Search for Astrophysical Neutrinos from 1FLE Blazars with IceCube}",
      journal = {\apj},
         year = 2022,
        month = oct,
       volume = {938},
       number = {1},
          eid = {38},
        pages = {38},
          doi = {10.3847/1538-4357/ac8de4},
archivePrefix = {arXiv},
       eprint = {2207.04946},
 primaryClass = {astro-ph.HE},
       adsurl = {https://ui.adsabs.harvard.edu/abs/2022ApJ...938...38A}
}

@ARTICLE{IceCube_Blazar1_2017,
       author = {{Aartsen}, M.~G. and {Abraham}, K. and {Ackermann}, M. and {Adams}, J. and {Aguilar}, J.~A. and {Ahlers}, M. and {Ahrens}, M. and {Altmann}, D. and {Andeen}, K. and {Anderson}, T. and {Ansseau}, I. and {Anton}, G. and {Archinger}, M. and {Arguelles}, C. and {Arlen}, T.~C. and {Auffenberg}, J. and {Axani}, S. and {Bai}, X. and {Barwick}, S.~W. and {Baum}, V. and {Bay}, R. and {Beatty}, J.~J. and {Becker Tjus}, J. and {Becker}, K.-H. and {BenZvi}, S. and {Berghaus}, P. and {Berley}, D. and {Bernardini}, E. and {Bernhard}, A. and {Besson}, D.~Z. and {Binder}, G. and {Bindig}, D. and {Bissok}, M. and {Blaufuss}, E. and {Blot}, S. and {Boersma}, D.~J. and {Bohm}, C. and {B{\"o}rner}, M. and {Bos}, F. and {Bose}, D. and {B{\"o}ser}, S. and {Botner}, O. and {Braun}, J. and {Brayeur}, L. and {Bretz}, H.-P. and {Burgman}, A. and {Casey}, J. and {Casier}, M. and {Cheung}, E. and {Chirkin}, D. and {Christov}, A. and {Clark}, K. and {Classen}, L. and {Coenders}, S. and {Collin}, G.~H. and {Conrad}, J.~M. and {Cowen}, D.~F. and {Cruz Silva}, A.~H. and {Daughhetee}, J. and {Davis}, J.~C. and {Day}, M. and {de Andr{\'e}}, J.~P.~A.~M. and {De Clercq}, C. and {del Pino Rosendo}, E. and {Dembinski}, H. and {De Ridder}, S. and {Desiati}, P. and {de Vries}, K.~D. and {de Wasseige}, G. and {de With}, M. and {DeYoung}, T. and {D{\'\i}az-V{\'e}lez}, J.~C. and {di Lorenzo}, V. and {Dujmovic}, H. and {Dumm}, J.~P. and {Dunkman}, M. and {Eberhardt}, B. and {Ehrhardt}, T. and {Eichmann}, B. and {Euler}, S. and {Evenson}, P.~A. and {Fahey}, S. and {Fazely}, A.~R. and {Feintzeig}, J. and {Felde}, J. and {Filimonov}, K. and {Finley}, C. and {Flis}, S. and {F{\"o}sig}, C.-C. and {Franckowiak}, A. and {Fuchs}, T. and {Gaisser}, T.~K. and {Gaior}, R. and {Gallagher}, J. and {Gerhardt}, L. and {Ghorbani}, K. and {Giang}, W. and {Gladstone}, L. and {Glagla}, M. and {Gl{\"u}senkamp}, T. and {Goldschmidt}, A. and {Golup}, G. and {Gonzalez}, J.~G. and {G{\'o}ra}, D. and {Grant}, D. and {Griffith}, Z. and {Haack}, C. and {Haj Ismail}, A. and {Hallgren}, A. and {Halzen}, F. and {Hansen}, E. and {Hansmann}, B. and {Hansmann}, T. and {Hanson}, K. and {Hebecker}, D. and {Heereman}, D. and {Helbing}, K. and {Hellauer}, R. and {Hickford}, S. and {Hignight}, J. and {Hill}, G.~C. and {Hoffman}, K.~D. and {Hoffmann}, R. and {Holzapfel}, K. and {Homeier}, A. and {Hoshina}, K. and {Huang}, F. and {Huber}, M. and {Huelsnitz}, W. and {Hultqvist}, K. and {In}, S. and {Ishihara}, A. and {Jacobi}, E. and {Japaridze}, G.~S. and {Jeong}, M. and {Jero}, K. and {Jones}, B.~J.~P. and {Jurkovic}, M. and {Kappes}, A. and {Karg}, T. and {Karle}, A. and {Katz}, U. and {Kauer}, M. and {Keivani}, A. and {Kelley}, J.~L. and {Kemp}, J. and {Kheirandish}, A. and {Kim}, M. and {Kintscher}, T. and {Kiryluk}, J. and {Kittler}, T. and {Klein}, S.~R. and {Kohnen}, G. and {Koirala}, R. and {Kolanoski}, H. and {Konietz}, R. and {K{\"o}pke}, L. and {Kopper}, C. and {Kopper}, S. and {Koskinen}, D.~J. and {Kowalski}, M. and {Krings}, K. and {Kroll}, M. and {Kr{\"u}ckl}, G. and {Kr{\"u}ger}, C. and {Kunnen}, J. and {Kunwar}, S. and {Kurahashi}, N. and {Kuwabara}, T. and {Labare}, M. and {Lanfranchi}, J.~L. and {Larson}, M.~J. and {Lennarz}, D. and {Lesiak-Bzdak}, M. and {Leuermann}, M. and {Leuner}, J. and {Lu}, L. and {L{\"u}nemann}, J. and {Madsen}, J. and {Maggi}, G. and {Mahn}, K.~B.~M. and {Mancina}, S. and {Mandelartz}, M. and {Maruyama}, R. and {Mase}, K. and {Maunu}, R. and {McNally}, F. and {Meagher}, K. and {Medici}, M. and {Meier}, M. and {Meli}, A. and {Menne}, T. and {Merino}, G. and {Meures}, T. and {Miarecki}, S. and {Middell}, E. and {Mohrmann}, L. and {Montaruli}, T. and {Moulai}, M. and {Nahnhauer}, R.},
        title = "{The Contribution of Fermi-2LAC Blazars to Diffuse TeV-PeV Neutrino Flux}",
      journal = {\apj},
         year = 2017,
        month = jan,
       volume = {835},
       number = {1},
          eid = {45},
        pages = {45},
          doi = {10.3847/1538-4357/835/1/45},
archivePrefix = {arXiv},
       eprint = {1611.03874},
 primaryClass = {astro-ph.HE},
       adsurl = {https://ui.adsabs.harvard.edu/abs/2017ApJ...835...45A}
}

@ARTICLE{Yoast-Hull2013,
       author = {{Yoast-Hull}, Tova M. and {Everett}, John E. and {Gallagher}, III, J.~S. and {Zweibel}, Ellen G.},
        title = "{Winds, Clumps, and Interacting Cosmic Rays in M82}",
      journal = {\apj},
         year = 2013,
        month = may,
       volume = {768},
       number = {1},
          eid = {53},
        pages = {53},
          doi = {10.1088/0004-637X/768/1/53},
archivePrefix = {arXiv},
       eprint = {1303.4305},
 primaryClass = {astro-ph.HE},
       adsurl = {https://ui.adsabs.harvard.edu/abs/2013ApJ...768...53Y}
}

@ARTICLE{Chevalier1985,
       author = {{Chevalier}, R.~A. and {Clegg}, A.~W.},
        title = "{Wind from a starburst galaxy nucleus}",
      journal = {\nat},
         year = 1985,
        month = sep,
       volume = {317},
       number = {6032},
        pages = {44-45},
          doi = {10.1038/317044a0},
       adsurl = {https://ui.adsabs.harvard.edu/abs/1985Natur.317...44C}
}

\end{document}